\documentclass[pdflatex,sn-mathphys-num]{sn-jnl}

\usepackage{graphicx}%
\usepackage{multirow}%
\usepackage{amsmath,amssymb,amsfonts}%
\usepackage{amsthm}%
\usepackage{mathrsfs}%
\usepackage[title]{appendix}%
\usepackage{xcolor}%
\usepackage{textcomp}%
\usepackage{manyfoot}%
\usepackage{booktabs}%
\usepackage{array}%
\usepackage{colortbl}%
\usepackage{placeins}
\begin{document}


\title{Detecting and localizing network anomalies from end-to-end active measurements}


\author*[1,4]{\fnm{Petya} \sur{Vasileva}}
\email{petyav@umich.edu}

\author[3]{\fnm{Ilija} \sur{Vukotic}}

\author[2]{\fnm{Marian} \sur{Babik}}
\email{marian.babik@cern.ch}

\author[4]{\fnm{Alexander} \sur{Penev}}

\author[5]{\fnm{Yuval} \sur{Shavitt}}

\author[1]{\fnm{Shawn} \sur{McKee}}
\email{smckee@umich.edu}

\affil*[1]{
    \orgname{University of Michigan},
    \orgaddress{
        \city{Ann Arbor},
        \state{MI},
        \country{USA}
    }
}

\affil[2]{
    \orgname{CERN},
    \orgaddress{
        \city{Geneva},
        \country{Switzerland}
    }
}

\affil[3]{
    \orgname{University of Chicago},
    \orgaddress{
        \city{Chicago},
        \state{IL},
        \country{USA}
    }
}

\affil[4]{
    \orgname{University of Plovdiv},
    \orgaddress{
        \city{Plovdiv},
        \country{Bulgaria}
    }
}

\affil[5]{
    \orgname{Tel Aviv University},
    \orgaddress{
        \city{Tel Aviv},
        \country{Israel}
    }
}

\abstract{
End-to-end measurements can reveal network degradation but rarely identify where it originates, particularly across independently operated networks where routes are dynamic and observations incomplete. We present a routing-aware framework that combines traceroutes, packet loss, one-way delay, and throughput measurements to triage performance anomalies and localize the path regions most consistent with the observations.  
Developed for the data-intensive scientific workflows of the Worldwide LHC Computing Grid (WLCG), the system operates on the production perfSONAR mesh to distinguish benign rerouting from degrading paths, and investigate problems on otherwise stable paths. It combines evidence across source-destination pairs to attribute route changes and uses sparse network tomography to localize shared packet loss and delay. The same tools work proactively, as alerts on every build, and retrospectively, to investigate an incident after the fact. 
We describe the framework, its operational deployment, and its evaluation against known incidents, operator trouble tickets, held-out prediction, and observed network changes. The results show how heterogeneous active measurements can provide explainable, operationally useful localization evidence without direct access to network-internal monitoring systems.}


\maketitle

\section{Introduction}\label{sec:1}

In October 2026, eighteen site pairs of the Worldwide LHC Computing Grid (WLCG) were losing packets toward the same laboratory, the Rutherford Appleton Laboratory in the UK: nine toward its Tier-1 centre, UK-RAL, and nine toward the Tier-2 beside it, UK-RALPP. The loss was around half a percent, enough to make a long TCP transfer several times slower \cite{ref32}. Each sending site saw its own tests to RAL lose packets. On the way, the packets crossed the sites' campus networks and Janet, the UK's national research network, each run by a different team that sees only its own routers. The measurements place the loss in one region, at the entry from Janet into RAL. This is the normal condition of the LHC experiments: they depend on a network that is not theirs. Data moves between the Tier-0 at CERN, 15 Tier-1 centres and about 170 Tier-2 sites over the LHCOPN and LHCONE overlays \cite{ref7,ref24}, which ride on the national research networks. When a transfer is slow, the experiment sees the symptom, but rarely can tell the cause. The LHCOPN alone carried about 894 PB in the twelve months to October 2026 \cite{ref24}. The High-Luminosity LHC is planned for a ten times increase in data rate \cite{ref31}, to an aggregate of about 4.8 Tbps, roughly 50 PB a day \cite{ref30}, and Run 4 roadmap puts network visibility alongside bandwidth \cite{ref30}. The measurements between the sites are where that visibility comes from \cite{ref28}.

The WLCG perfSONAR mesh \cite{ref2} records network measurements between pairs of sites (an ordered pair, source to destination, is a corridor): one-way delay (OWD) and packet loss, TCP throughput, and the routed path with traceroute (Table~\ref{tab:signals}). There have been several attempts to build an effective system on these data (Section~\ref{sec:1.1}). Ours runs live on the full mesh \cite{ref52}, combines the mesh's one-way delay, loss, throughput and traceroute tests over IPv6, and gives operators the tools to answer the questions they most often ask:

\begin{itemize}
\item Which site pairs experience issues?
\item Is a routing change involved?
\item What do the measurements show?
\item Which part of the path could be blamed?
\end{itemize}

Our earlier routing-aware triage \cite{ref1} answered the first two: a graph-based detector scores every traceroute against the corridor's usual paths, and the co-occurrence of routing anomalies with degraded samples classifies each corridor. This paper answers the other two and presents the complete system. Its localization turns the whole mesh into one fitting problem and places a degradation on a segment of the path, a set of elements the measurements cannot tell apart, with a range: where to start the investigation, not which device.

The fourth question is the classical problem of network tomography \cite{ref4,ref5}. Here the paths are measured and every site pair is a probe. A fault on a shared element, one that touches all the traffic through it, shows on every corridor that crosses it, while the corridors that avoid it stay clean and so clear the elements they cross. Against that, load balancing splits a corridor's traffic over parallel links, traceroutes stop running, two thirds of the paths have non-responsive hops, and some pairs are tested far more often than the rest. A method that works here has to hold under all of that.

Five goals shaped the system. They come from what the earlier triage \cite{ref1} taught in operation, and each is a contribution of this paper. (1) The system uses every kind of test together, since no single one tells the whole story of a corridor. (2) It draws attention to the events that last longer or affect many corridors. (3) It lets operators explore and check the findings, because an alarm without evidence behind it is ignored; inspection tools make resolution fast. (4) It reports where to look for the cause with the certainty the data allows, evaluated, in the absence of ground truth, against known incidents and the operators' own tickets (Sections~\ref{sec:4.2} and \ref{sec:5}). (5) It hands the findings to the people who can act, at every build of the full production mesh. Every outcome rests on stated constants and on measurements an operator can see, and the whole runs without labelled training data, which the network does not provide.

This paper extends the conference version \cite{ref1}, which introduced the routing-change detector, the per-corridor shift test and a four-class triage on three incidents. The detector and the shift test are kept with the revisions Section~\ref{sec:4.1} gives. The rest is new. The three incidents and the Amsterdam-London cable fault of \cite{ref1} return as evaluation windows for the localization, which did not exist then.

\subsection{Related work}\label{sec:1.1}

\textbf{Network tomography.} Inferring what happens on links from measurements taken at the ends goes back to Vardi's traffic matrices \cite{ref8} and was developed for loss and delay as Internet tomography \cite{ref4,ref9}. The measurement paths form a routing matrix, the link quantities are solved for under additivity, and binary and sparse formulations let a few bad links explain the bad paths \cite{ref5,ref10,ref11}. The Boolean localizer of Section~\ref{sec:5.3} stands for these binary formulations. Zhao, Chen and Bindel \cite{ref38} characterized what such a system can identify, the minimal identifiable link sequences, and diagnosed at that granularity. Our localization is not restricted to them. It merges the elements that the measured paths cannot tell apart, and where other dependencies remain the sparsity penalty chooses (Section~\ref{sec:4.2.3}). Load-balanced branches enter as fractions, and the unknowns extend to the ends of a corridor.

\textbf{Fault localization in operated networks.} Risk modelling \cite{ref12}, dependency inference \cite{ref13,ref14}, 007 \cite{ref15} and NetBouncer \cite{ref40} localize failures from the components or paths that failed flows and probes crossed, inside one operator's network with its topology and probes at hand. Pingmesh \cite{ref46}, the closest operated counterpart of a full mesh, probes between the servers of a data centre and reads the result against the topology its operator knows. A multi-domain research network offers neither: the mesh sees only the hops that answer, and the networks between two sites belong to different organizations. The evidence has to be presentable to each of them, which is why segments are reported with the paths drawn and the share of traceroutes on each hop. Measured from the edge, iPlane \cite{ref33} predicted path properties from a probing plane, NetDiagnoser \cite{ref34} localized reachability failures from end-to-end probes with the working paths as constraints, and BlameIt \cite{ref41} placed the latency of a cloud provider's clients in the cloud, the middle networks or the client's network, from the provider's side. The mesh adds continuous measurements on four signals over years, path distributions in place of one path per pair, and operators' tickets to check the result against. Tulip \cite{ref47} localized loss and delay along one path by probing its routers, which needs routers that answer the probes faithfully. Interconnects in particular have been probed from the edge for persistent congestion \cite{ref48}, and their borders inferred from traceroutes \cite{ref49,ref50}. Section~\ref{sec:7} returns to why they are the hardest places to localize.

\textbf{Active measurement meshes.} perfSONAR \cite{ref2} gives the research networks a common toolkit, and the WLCG mesh \cite{ref3} runs it between pairs of its sites. Paris traceroute \cite{ref16} showed how load balancing confuses per-path measurement, which is why branches enter the routing matrix as fractions. Our previous work \cite{ref1} added the routing-aware triage this paper revises, with path embeddings in the manner of DeepWalk \cite{ref17} and node2vec \cite{ref18}. Fontugne et al. \cite{ref39} detect delay and forwarding changes in RIPE Atlas traceroutes from per-link delay differences, mesh-wide and without labels, the closest published detector to ours. There a stub network that hosted probes but no targets went unmonitored. In a mesh every site is a destination as well as a source, so the ends are crossed from every vantage point and enter the localization as elements of their own.

\textbf{Detection in perfSONAR data.} The mesh has been mined more for detection than for localization. NTA-CAD detected delay plateaus per path and read the events of paths sharing a segment together through the traceroute topology, ranking the correlated ones for an operator's drill-down \cite{ref19}. Its successors replaced the topology by a principal-component analysis of the delay series \cite{ref20}. PuNDIT ran Pythia's diagnosis on the raw delay streams at OSG and WLCG sites \cite{ref21}, and recent work detects with boosted trees and autoencoders \cite{ref22,ref23} without localizing. NTA-CAD is the nearest in aim. The difference is the output: a ranking of co-occurring events for a human to inspect, against a value per path segment with a range, estimated from the path of every probe on the full mesh. The site average of Section~\ref{sec:5.3}, which predicts a corridor from the other corridors of its sites without their paths, stands for this detection without localization.

\section{Data}\label{sec:2}

The measurements come from the WLCG perfSONAR mesh, read from the OSG/WLCG Elasticsearch indices \cite{ref2,ref3}, IPv6 only: the family the collaboration's roadmap plans as the only one on the LHCOPN from the end of 2026 and on LHCONE by 2030 \cite{ref30}. The method does not depend on the address family and applies in principle to IPv4, on which it is not evaluated in this paper. A corridor is an ordered site pair. Most corridors are measured by several host pairs, since sites run separate latency and bandwidth hosts. Sites are named as the collaboration names them, with a country code where it helps, as in UK-LIV $\rightarrow$ DE-DESY-ZN. RAL and RALPP are the Tier-1 and the Tier-2 at the Rutherford Appleton Laboratory, PIC is the Spanish Tier-1, MWT2, NET2 and GLOW are US Tier-2s, and LPNHE is a Paris laboratory.

Every run judges a detection window against the reference window that precedes it. The reference window can itself hold a reroute or a chronic problem (Section~\ref{sec:7}). Every window in this paper has 48 hours of detection. Its reference window is 7 days for the paths and longer for the continuous measurements, which need more data for a reliable reference value: 14 days for delay and 30 for throughput and retransmits. That gives a host pair about 2,000 latency samples and 80 throughput tests. The windows of Section~\ref{sec:5} are each built around an incident and named after it. The 11-13 October 2026 window is not. It is a snapshot of the live dashboard \cite{ref52}, taken because it was recent and showed the chronic loss into RAL of Section~\ref{sec:1}. It serves as the running example of Sections~\ref{sec:3} and \ref{sec:4}.

\textbf{Which network the mesh measures.} The tests follow the path of the perfSONAR hosts. Hosts in the same announced prefixes as the site's storage use the same routing service as its transfers, but not necessarily the same path or the same treatment, by a firewall for instance. At most sites both are inside the prefixes announced on LHCONE or LHCOPN and registered so in the WLCG site registry. At some both are outside, and tests and transfers then both use the general R\&E network, the research networks' routed service outside the overlays. The triage and the localization treat both kinds of corridor alike. Section~\ref{sec:5.4} states which kind of path the RAL finding was measured on, since a problem on a general R\&E path may not touch the transfers at all.

\begin{table}[!htbp]
\caption{The mesh's signals: the test behind each, its cadence per host pair, the triage's per-sample degradation rule, and the observation the localization reads from it. The 11-13 October window with the 7 days before it, 4 to 13 October, holds about 2.3 million traceroutes, 10 million one-way delay and loss measurements and 12 thousand throughput tests. On the corridors the triage judges, it holds about 9,000 traceroutes an hour and loss samples for about 520 host pairs in every hour.}\label{tab:signals}%
\footnotesize\begin{tabular}{@{}>
{\raggedright\arraybackslash}p{0.15\textwidth}>
{\raggedright\arraybackslash}p{0.19\textwidth}>
{\raggedright\arraybackslash}p{0.16\textwidth}>
{\raggedright\arraybackslash}p{0.19\textwidth}>
{\raggedright\arraybackslash}p{0.18\textwidth}@{}}
\toprule
Signal & Test & Cadence per host pair & Per-sample degradation in the triage \cite{ref1} & Observation in this paper \\
\midrule
\arrayrulecolor{gray!40}
Packet loss & OWAMP, continuous at 10 packets/s, read as 10-minute aggregates & 1-minute summaries, read per 10 min & loss $\geq$ 0.5\% & mean loss of the hour,~\% \\
\hline
One-way delay & the same OWAMP stream, the 95th percentile of the aggregate's one-minute medians & as loss & p95 $\geq$ 1.5 $\times$ the host pair's reference p95 & p95 minus reference p95, ms, floored at 0, per hour \\
\hline
Throughput & iperf3, TCP, 30 s with the first 5 s omitted & every 6 h with up to 3 h of slip, run when the host is free & below 0.65 $\times$ the corridor's reference, the median over its host pairs of their mean & tests below the threshold, counted on the localization cards \\
\hline
TCP retransmits & the same iperf3 test & with the throughput test & a rise of 0.11\% of segments above the pair's usual & tests flagged by the triage's rule, counted on the localization cards \\
\hline
Path & traceroute & 10 min & scored by the routing detector & hops, links and ends per traceroute \\
\arrayrulecolor{black}
\botrule
\end{tabular}
\end{table}

\textbf{Properties of the traceroutes.} A corridor rarely has one path: routers hash flows over parallel links, so consecutive traceroutes of the same host pair take different branches. About 65\% of the traceroutes have at least one TTL that did not answer, and which hop is non-responsive varies from probe to probe. A router answers from several interface addresses (aliasing), so two traceroutes of one corridor rarely match hop for hop even when nothing has changed. And most path changes have little effect on performance: in the five evaluation windows of Section~\ref{sec:5.1}, corridors whose path moved inside one network are degraded no more often than corridors whose path did not move. A path change is therefore reported as a problem only when degradation co-occurs with it (Section~\ref{sec:3.1}). On its own it is informational.

\textbf{Properties of the other signals.} Throughput is heavy and sparse: a test is a 30-second TCP transfer, 2.6 a day per host pair on average, an important signal but not one to localize on. The bandwidth hosts are not the latency hosts, because the two tests interfere on one host \cite{ref3}, so each signal is read against the paths of its own host pair. One-way delay subtracts the sender's clock from the receiver's, so a clock offset shifts one direction up and the other down (Section~\ref{sec:3.2}). A constant offset cancels in the rise over the host pair's own reference p95 that the localization reads, though not in the triage's ratio. Coverage is uneven: depending on the signal, 59 to 71\% of the corridors are measured in both directions, and tests stop and resume.

\section{The system at a glance}\label{sec:3}

\begin{figure}[!htb]
\centering
\includegraphics[width=1.00\textwidth]{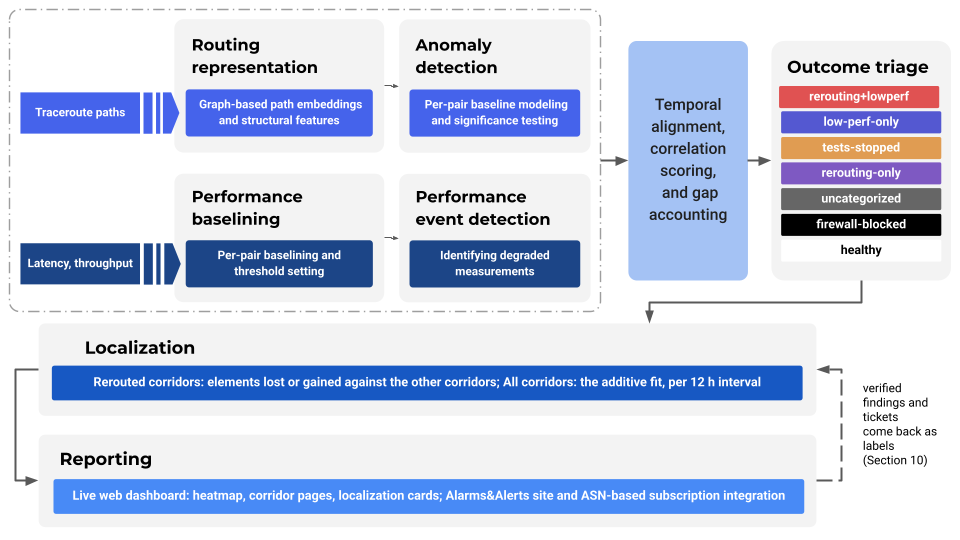}
\caption{The stages of one build and what flows between them. The dashed arrow is the feedback loop of Section~\ref{sec:6}.}\label{fig:1}
\end{figure}

The system turns the mesh's raw measurements into a short list of findings at every build: which corridors changed route, which degraded, and which segment of the path carries the degradation. Figure~\ref{fig:1} shows its stages. A build reads the samples of the detection window and of the reference windows of Section~\ref{sec:2}, kept per host pair. The performance track sets thresholds per pair from the reference window and flags degraded samples (Section~\ref{sec:3.1}). The routing track scores every traceroute against the pair's reference paths (Section~\ref{sec:4.1}). Their co-occurrence gives each corridor an outcome. The reroute attribution (Section~\ref{sec:3.3}) and the degradation attribution (Sections~\ref{sec:3.4} and \ref{sec:4.2}) localize the route changes and the degradations. The reporting (Section~\ref{sec:6}) shows them on a dashboard, posts them to an operations channel and archives them.

\subsection{Triage heatmap}\label{sec:3.1}

The triage gives every corridor with enough tests one of seven outcomes, defined in Table~\ref{tab:outcomes}, so that an operator sees at a glance whether the route changed with the degradation. It runs before any localization and decides which outcome applies. The rules extend those of the triage paper \cite{ref1}: degradation is judged per sample in sliding windows, tests stopped and the chronic flag are new, and the localization's reporting thresholds derive from the triage's (Section~\ref{sec:4.2.4}).

\textbf{Degraded samples.} Each signal has a per-sample rule, given in Table~\ref{tab:signals}. Loss is judged against a fixed share of packets. Delay and throughput are judged relative to the pair's own reference, because the corridors' delays span two orders of magnitude. Retransmits are judged as a rise above the pair's usual rate, because a test that fills the pipe is expected to overflow the bottleneck buffer. The levels are the operational conventions of the triage paper \cite{ref1}, stated, set by judgement and tuned to no score.

\textbf{The seven outcomes.} Under a routing shift (Section~\ref{sec:4.1}), a corridor is rerouting with low performance when its degradation coincides with the shift: its degraded samples fall where its traceroutes are anomalous, or its throughput collapses with the shift. A shift without such degradation is rerouting only. Without a shift, a corridor is perf-only when its degradation is sustained: enough of its delay or loss samples are degraded within one sliding window, or most of its throughput tests are low. A corridor with some degraded samples, too few for either rule, is uncategorized. A corridor with no degraded sample is healthy. Tests stopped applies whatever the route did. Without a shift, firewall-blocked is loss near 100\% throughout: the test is filtered. Tests stopped means the tests ran before the period and stopped in it, usually because of the perfSONAR host, though a network outage stops them too. It is the one outcome given without the minimum of tests below. When only one signal stops, the class does not change. Table~\ref{tab:constants} gives the counts and shares behind each rule.

\begin{figure}[!htb]
\centering
\includegraphics[width=1.00\textwidth]{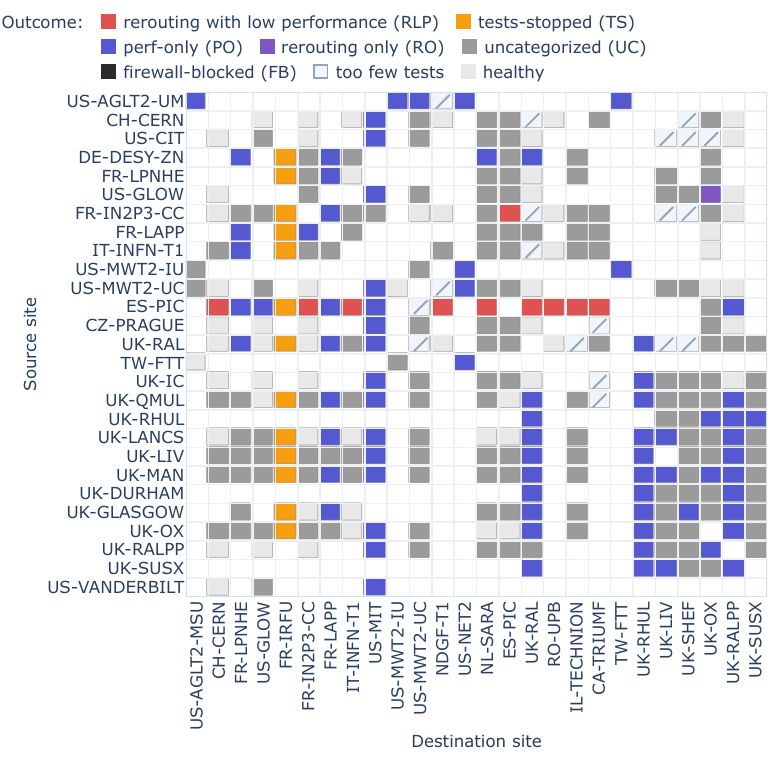}
\caption{The outcomes of the 11-13 October 2026 window in the dashboard's heatmap, with the paper's site names: sources as rows, destinations as columns, restricted to the sites with at least one flagged corridor. Two sites are omitted. A slash marks a corridor with too few tests to judge. The tests-stopped column is FR-IRFU under the name it carried until 10 October.}\label{fig:2}
\end{figure}

A corridor needs 50 traceroutes in the window and 50 performance tests in the reference window to be triaged. The outcomes are ordered, and a corridor that meets more than one rule takes the first that applies: TS, RLP, RO, PO, FB, UC. Every triaged corridor has exactly one outcome. A corridor is marked chronic, and keeps its class, when its loss or delay is degraded in at least half of the period's windows and was degraded by the same rule on at least four of the last seven days of the reference window. The outcomes form the dashboard's heatmap (Figure~\ref{fig:2}), one cell per corridor and one colour per class.

\begin{table}[!htbp]
\caption{The seven outcomes of the triage: whether the routing shifted, what the performance did, and how the outcome reads.}\label{tab:outcomes}%
\footnotesize\begin{tabular}{@{}>{\raggedright\arraybackslash}p{0.17\textwidth}>{\raggedright\arraybackslash}p{0.08\textwidth}>{\raggedright\arraybackslash}p{0.22\textwidth}>{\raggedright\arraybackslash}p{0.40\textwidth}@{}}
\toprule
Outcome & Routing shift & Performance & Reads as \\
\midrule
\arrayrulecolor{gray!40}
RLP rerouting with low performance & yes & degraded, co-occurring with the routing shift & a network problem coinciding with the route change, not necessarily caused by it \\
\hline
RO rerouting only & yes & no degradation aligned with the shift & a reroute without impact; informational \\
\hline
PO perf-only & no & degraded (share or throughput rule met) & a network problem with no route change detected \\
\hline
UC uncategorized & no & weak: some degraded samples, below the share rule & watch, not alert; below the decision level \\
\hline
FB firewall-blocked & no & loss near 100\% through the reference window and most of the window & the test is filtered, not the traffic; the performance signal is not reliable \\
\hline
TS tests-stopped & any & no judgeable samples in the period, tests ran before & the measurement stopped, usually at the perfSONAR host, though a network outage stops it too \\
\hline
healthy & no & no degraded sample & nothing to report \\
\arrayrulecolor{black}
\botrule
\end{tabular}
\end{table}

\textbf{Examples.} In the 11-13 October 2026 window (Figure~\ref{fig:2}), ES-PIC $\rightarrow$ CH-CERN is rerouting with low performance. Every traceroute of the window runs through RedIRIS and GÉANT instead of the LHCOPN circuit of the reference route, which the Madrid-Marseille fibre cut of Section~\ref{sec:5.2} took down on 10 October. A tenth of its delay and loss samples are degraded alongside the routing events. US-MWT2-UC $\rightarrow$ US-NET2 is perf-only and chronic: the route is unchanged and every loss sample of the window is degraded, as in the reference window. Thirteen site pairs, all ending at FR-IRFU, are tests-stopped: their traceroutes stop on 10 October, when the site's name changed in the measurement metadata. The class reports that a measurement ended, not why.

\subsection{The corridor view}\label{sec:3.2}

\begin{figure}[htb]
\centering
\includegraphics[width=1.00\textwidth]{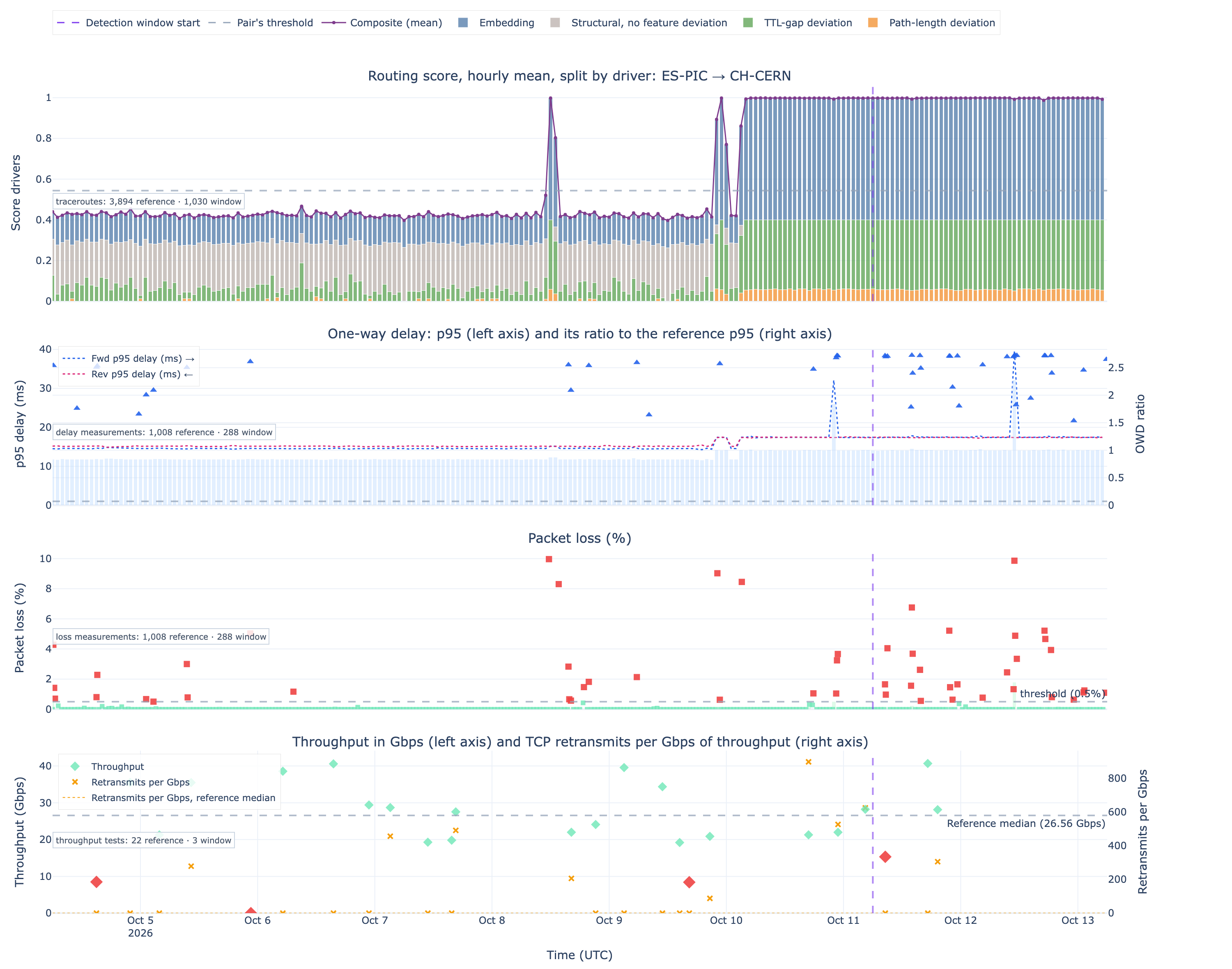}
\caption{The corridor page of ES-PIC $\rightarrow$ CH-CERN in the 11-13 October window. The routing score per hour is split into its drivers against the pair's threshold (dashed), the grey part being the structural term that no single feature carries. The page also shows the one-way delay p95 in both directions with its ratio to the reference p95, the loss against the 0.5\% line, and the throughput tests with their retransmits against the reference median. The dashed vertical line is the start of the detection window. The reroute of 10 October, the Madrid-Marseille fibre cut of Section~\ref{sec:5.2}, lies inside the reference window.}\label{fig:3}
\end{figure}

The page of a corridor shows what the triage judged, so that an outcome can be checked. It draws the measurements the outcome rests on, on one time axis across the reference window and the detection window, against the lines they are judged by (Figure~\ref{fig:3}). A test that stops is drawn as a gap, not as zero, because a stopped test is a finding of its own (Section~\ref{sec:3.1}). On the page of ES-PIC $\rightarrow$ CH-CERN the score rises from 0.4 to 1.0 on 10 October, on the embedding and TTL-gap drivers, and the delay p95 steps from 14.6 to 17.4 ms with it. A day later the share of loss samples above the line grows from 2 to 9\%. The 27 hours of the reroute that fall inside the reference window are visible as such.

Delay is drawn in both directions when the reverse host pair is measured. A rise in one direction with the other unchanged is a queue or a detour on that direction's path, and the per-hop round-trip times beside the paths say where along it. A rise in one direction mirrored by a fall in the other is the clock of one host, not the network. The page does not decide anything: the thresholds are visible, and an operator who disagrees with an outcome can see which sample crossed which line.

\subsection{Reroute attribution}\label{sec:3.3}

For the corridors flagged by the shift (the RLP and RO classes of Section~\ref{sec:3.1}), the attribution names the path elements that the flagged corridors lost or gained between the reference and the detection window and the unflagged corridors did not. A path element here is an adjacency between two networks or a link between two consecutive answering hops. A corridor has lost an element when its reference traceroutes carried it and the window's no longer do, by the share thresholds in Table~\ref{tab:constants}. Gained is the mirror. The unflagged corridors, uncategorized and healthy, are the control. A one-sided Fisher exact test on the two groups gives the element's p-value, and an element is reported when it clears the level in Table~\ref{tab:constants}, or when no unflagged corridor used it at all. A card needs a minimum number of flagged corridors.

\begin{figure}[htb]
\centering
\includegraphics[width=1.00\textwidth]{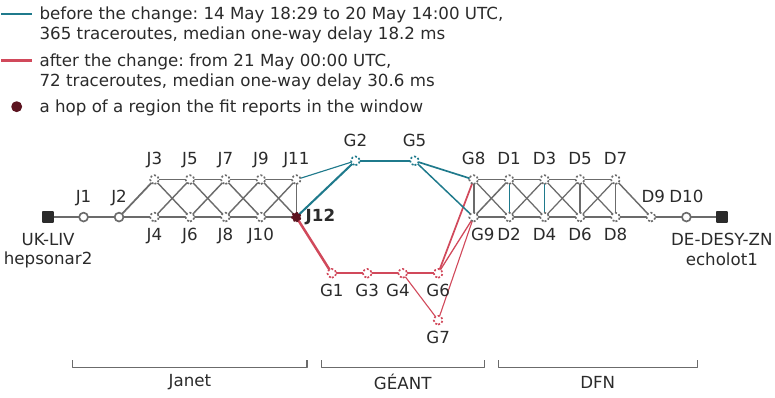}
\caption{The path of UK-LIV $\rightarrow$ DE-DESY-ZN in the Amsterdam-London window, from its traceroutes before the change (14 May 18:\allowbreak{}29 to 20 May 14:\allowbreak{}00 UTC, 365 traceroutes) and after the new path settled (from 21 May, 72 traceroutes). Each hop is named by its network's initial, J for Janet, G for GÉANT and D for DFN, and numbered along the path. The hops both periods cross are grey and those of one period carry its colour. A dotted ring marks a hop that only part of the traceroutes cross, and the filled hop belongs to a region the localization reports in the window.}\label{fig:4}
\end{figure}

In the Amsterdam-London window (Section~\ref{sec:5.1}) the Janet $\rightarrow$ CERN adjacency was lost by 8 of the 49 flagged corridors and by none of the unflagged ones: the 8 are every corridor in the mesh that crossed it. Figure~\ref{fig:4} draws a corridor of the same window, UK-LIV $\rightarrow$ DE-DESY-ZN, whose path left GÉANT's London to Amsterdam link for a detour through Paris, Geneva and Frankfurt.

\textbf{Output.} The card shows the reference-window and detection-window paths with the share of traceroutes on each hop, the lost or gained element marked, and a table of the degradation of each carrying corridor with the share of its degraded samples that fell within 15 minutes of a rerouted traceroute.

\subsection{Degradation attribution}\label{sec:3.4}
\begin{figure}[htb]
\centering
\includegraphics[width=1.00\textwidth]{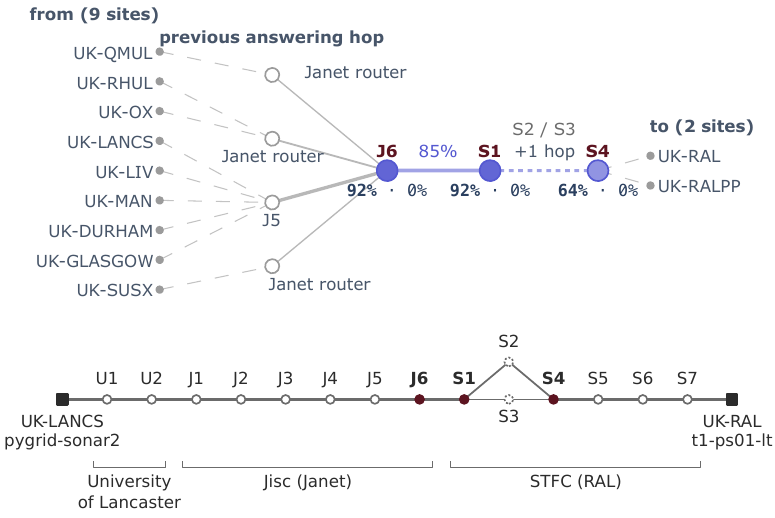}
\caption{A localization card for loss in the 11-13 October 2026 window: the Janet segment into RAL, crossed by the 18 attributed corridors, nine into the RAL Tier-1 and nine into RALPP. Top, the card's path figure: the region's hops filled, the sending sites and the hop before them on the left and the receiving sites on the right. Under each hop stand the shares of traceroutes that cross it, of the attributed corridors in the intervals in which the region is reported and of the healthy corridors in the same intervals. On each edge stands the share of traceroutes in which its two hops answer one after the other, 85\% for the first two hops. The dotted edge marks one more hop between the second and the third on the paths into the Tier-1. Bottom, the per-hop path of Lancaster to the Tier-1, the same in the reference and the detection window. Hops are named by their network's initial and their place along the path, a dotted ring marks a hop that only part of the traceroutes cross, and the registered holders of the hops' addresses stand beneath. The segment's hops are J6, S1 and S4. The localization attributes 0.26 to 0.57\% of packets to the segment.}\label{fig:5}
\end{figure}
The degradation attribution shows where on the path the loss or the added delay can be attributed, for every corridor at once. It attributes each interval's loss and delay to the hops, links and path ends that the corridors' traceroutes cross (Section~\ref{sec:4.2}), so that corridors sharing an element explain each other. It reports a region of the path: the few path elements that explain the degradation signal. The operator sees one card per reported region (Figure~\ref{fig:5}), which says who is affected and where to start. The corridor pages of Section~\ref{sec:3.2} provide further details.

\section{Methods}\label{sec:4}

\subsection{Routing-change detection}\label{sec:4.1}

A corridor is a routing-shift candidate when its paths in the detection window are unlike its paths in the reference window, judged by the detector of \cite{ref1}, which embeds the whole mesh's traceroutes and takes each pair's norms from its reference window. This section gives what the rest of the system needs from it, with the per-pair norms that revise it.

\textbf{The graph.} The traceroutes of both windows form one graph whose nodes are hops, IPv6 addresses coarsened to their /64 prefix and scoped by their network, with the network itself as a node above them. Node embeddings are learned from first-order weighted random walks over this graph with the skip-gram model, as node2vec \cite{ref18} does with its return and in-out parameters set to 1. That setting is DeepWalk \cite{ref17} with edge weights. A path's embedding is the mean of its hops' embeddings.

\textbf{The score.} Each traceroute of the detection window gets a distance between its embedding and the centroid of its host pair's reference embeddings. The distance is combined with three structural features of the traceroute: its length, its share of repeated hops and its TTL gaps (hops that did not answer). Each is judged against the pair's norms, the medians of the pair's reference traceroutes. A per-pair threshold, the 80th percentile of the pair's reference scores and at least 0.3, marks a traceroute as anomalous. The mark feeds the shift test and the triage's co-occurrence rule and decides nothing by itself.

\textbf{The shift test.} A corridor shifts when its scores rose, in anomaly rate or median, and their distribution moved against its reference scores. For a corridor whose reference scores are stable, the move is read by the p95 or the Wasserstein distance, and for a noisy one by both the Wasserstein distance and the Kolmogorov-Smirnov statistic. A shared cutoff is the 95th percentile of the corridors' reference-internal distances, each corridor's first half of its own reference window against the second half, so that the cutoff is what no change looks like (Table~\ref{tab:constants}).

\subsection{Localization}\label{sec:4.2}

\begin{figure}[!htb]
\centering
\includegraphics[width=1.00\textwidth]{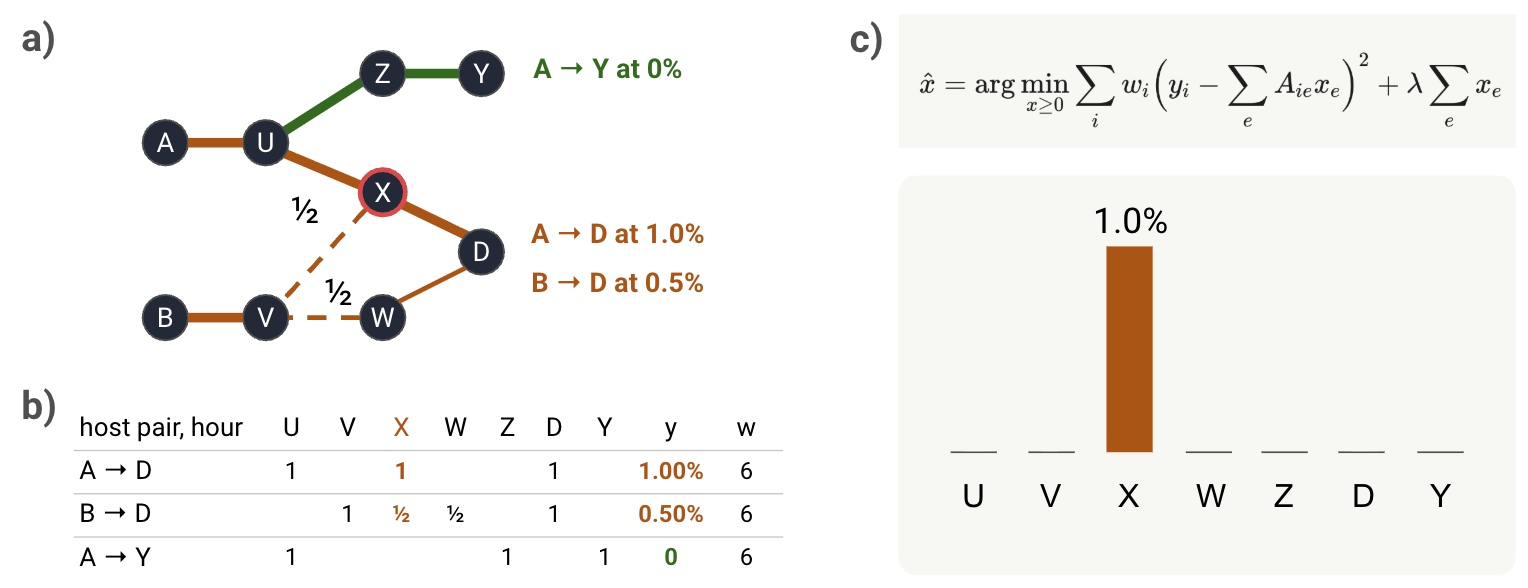}
\caption{The model on one hour of three host pairs. (a) The paths, each host pair's super path in the hour: A $\rightarrow$ D crosses U and X, B $\rightarrow$ D crosses V and then X or W in half of its traceroutes, and A $\rightarrow$ Y crosses U and Z. Beside each destination is the loss measured on the pair in that hour. (b) The design matrix: one row per host pair and hour, and one column per element, here the hops and the two ends, with links as further columns of the same kind. An entry is the share of the row's traceroutes crossing the element, so B $\rightarrow$ D sees half of the loss X adds. y is the row's mean loss and w its number of samples. (c) The fit: the weighted misfit of every row plus $\lambda$ per unit of loss placed anywhere, minimized over all rows at once, and its solution, 1.0\% on X and zero elsewhere. The clean A $\rightarrow$ Y holds U, Z and the Y end at zero. The D end cannot carry the loss: B $\rightarrow$ D would then measure 1.0\% and not 0.5\%, and non-negativity leaves nothing to offset it.}\label{fig:6}
\end{figure}

The localization says approximately where a degraded corridor degrades. It names a segment of the path, the set of elements the measurements cannot separate, with a range (Figure~\ref{fig:6}). It treats every measured value as the sum of the contributions of the elements on its path and finds the few elements that explain all corridors at once. This is network tomography on the raw hop-level traceroutes, with the mesh's own peculiarities built into the elements. It complements the reroute attribution of Section~\ref{sec:3.3}, which answers the other question: which part of a route changed.

In Figure~\ref{fig:6} the elements are U, V, W, X, Z and the two ends, and a row of the matrix is a super path. U and the A end, crossed by the same rows, would be one segment.

\subsubsection{Elements and the routing matrix}\label{sec:4.2.1}

Each traceroute yields a set of elements, in the terms of Table~\ref{tab:terms}. They are every answering hop, every link and the two ends of the corridor, as source site and destination site. A link is written u$\rightarrow$v, where v is the next answering hop after u, so a link may span hops that did not answer (Section~\ref{sec:7}). A hop and the links into and out of it are separate elements, because traffic can reach the same router over several links. A fault on one of those links degrades only the corridors that use that link, and a healthy corridor on another link clears that link, not the router's other links. The ends, source and destination, let a problem at a site's host be attributed to the site.

\begin{table}[!htbp]
\centering
\newsavebox{\localizationtermsbox}
\newsavebox{\localizationnotationbox}
\newlength{\localizationtableheight}
\newlength{\localizationtermspad}
\newlength{\localizationnotationpad}
\newcommand{\localizationterms}[1]{%
\footnotesize
\begin{tabular}[t]{@{}>{\raggedright\arraybackslash}p{0.27\linewidth}>{\raggedright\arraybackslash}p{\dimexpr0.73\linewidth-2\tabcolsep\relax}@{}}
\toprule
Term & Meaning \\
\midrule
\arrayrulecolor{gray!40}
Corridor & a source site and a destination site, in that direction \\
\noalign{\vskip #1}
\hline
Host pair & one measuring host at each site; the unit of a measurement \\
\noalign{\vskip #1}
\hline
Element & one thing a traceroute crosses: a hop, a link between answering hops, or a corridor end \\
\noalign{\vskip #1}
\hline
Super path & every element a host pair's traceroutes crossed in an hour, with the share that crossed it \\
\noalign{\vskip #1}
\hline
Row & one host pair in one hour: its value, weight and super path \\
\noalign{\vskip #1}
\hline
Interval & the twelve hours one fit sees \\
\noalign{\vskip #1}
\hline
Segment & the elements one estimate belongs to, which the rows cannot tell apart \\
\noalign{\vskip #1}
\hline
Region & reported segments on the same corridors' paths; one card \\
\noalign{\vskip #1}
\arrayrulecolor{black}
\botrule
\end{tabular}
}
\newcommand{\localizationnotation}[1]{%
\footnotesize
\begin{tabular}[t]{@{}>{\raggedright\arraybackslash}p{0.20\linewidth}>{\raggedright\arraybackslash}p{\dimexpr0.80\linewidth-2\tabcolsep\relax}@{}}
\toprule
Symbol & Meaning \\
\midrule
\arrayrulecolor{gray!40}
$i, e$ & a row and an element \\
\noalign{\vskip #1}
\hline
$x_e$ & contribution of element $e$, in the units of the signal, never negative \\
\noalign{\vskip #1}
\hline
$y_i$ & value of row $i$: the mean of the signal for one host pair in one hour \\
\noalign{\vskip #1}
\hline
$w_i$ & weight of row $i$: its number of samples \\
\noalign{\vskip #1}
\hline
$A_{ie}$ & share of the traceroutes of row $i$ that cross element $e$; row $i$ of $A$ is the row's super path \\
\noalign{\vskip #1}
\hline
$\lambda$ & penalty per unit of contribution, $\lambda = 2\tau W/n$ \\
\noalign{\vskip #1}
\hline
$\tau$ & reporting threshold of the signal (Section~\ref{sec:4.2.4}) \\
\noalign{\vskip #1}
\hline
$W, n$ & sum of the weights and number of host pairs in the interval \\
\noalign{\vskip #1}
\arrayrulecolor{black}
\botrule
\end{tabular}
}
\sbox{\localizationtermsbox}{%
\begin{minipage}{0.48\textwidth}\localizationterms{0pt}\end{minipage}}
\sbox{\localizationnotationbox}{%
\begin{minipage}{0.48\textwidth}\localizationnotation{0pt}\end{minipage}}
\setlength{\localizationtableheight}{\dimexpr\ht\localizationtermsbox+\dp\localizationtermsbox\relax}
\ifdim\dimexpr\ht\localizationnotationbox+\dp\localizationnotationbox\relax>\localizationtableheight
\setlength{\localizationtableheight}{\dimexpr\ht\localizationnotationbox+\dp\localizationnotationbox\relax}
\fi
\setlength{\localizationtermspad}{\dimexpr(\localizationtableheight-\ht\localizationtermsbox-\dp\localizationtermsbox)/8\relax}
\setlength{\localizationnotationpad}{\dimexpr(\localizationtableheight-\ht\localizationnotationbox-\dp\localizationnotationbox)/8\relax}
\begin{minipage}[t]{0.48\textwidth}
\vspace{0pt}
\caption{Terms used in the localization.}\label{tab:terms}
\localizationterms{\localizationtermspad}
\end{minipage}\hfill%
\begin{minipage}[t]{0.48\textwidth}
\vspace{0pt}
\caption{Notation used in the localization.}\label{tab:notation}
\localizationnotation{\localizationnotationpad}
\end{minipage}
\end{table}

A traceroute that does not reach its destination, ends two or more hops short of its host pair's median length and stops at a hop that the pair's other traceroutes pass on their way adds one element more, a cut at that hop: the place where its path broke off.

There is one row per host pair and hour and one column per element (Figure~\ref{fig:6}). An entry is the share of the row's traceroutes crossing the element, so a load-balanced branch or a path used for part of the hour enters as a fraction. One fit sees an interval of twelve hours, short enough that a fault ending inside the 48-hour window is not averaged over all of it. Shorter intervals give each fit fewer samples, and 6-hour intervals about doubled the false positives (Section~\ref{sec:7}). The row's value y is the mean of the signal over the hour, and its weight w is the number of samples. For loss, the signal is the share of packets lost. It is taken as a mean because loss comes in bursts of a minute or two (Section~\ref{sec:5.4}): the median of an hour's samples can be zero on a lossy corridor, and the mean is what adds along a path. For delay, the signal is each sample's p95 minus the host pair's reference p95, set to zero when negative, the statistic the triage's per-sample flag reads. The 11-13 October window gives over 25,000 rows for loss, about 6,000 per interval over 3,500 elements.

\subsubsection{The model}\label{sec:4.2.2}

\begin{equation}\label{eq:model}
y_i = \sum_e A_{ie}\, x_e + \varepsilon_i, \qquad x_e \ge 0, \qquad
\hat{x} = \arg\min_{x \ge 0} \sum_i w_i \Big( y_i - \sum_e A_{ie} x_e \Big)^2 + \lambda \sum_e x_e
\end{equation}

Table~\ref{tab:notation} lists the notation. The predicted value of a row is the sum of the contributions along its super path. The first term is the misfit, each row's squared residual weighted by its number of samples, so that fitting an hour's mean with weight w is the same as fitting its w samples one by one. The second charges $\lambda$ for every unit of contribution placed anywhere. Non-negativity encodes that an element cannot improve a path. The penalty prefers few non-zero elements, as a fault is sparse, and it sets the bar for entering: an element stays at zero until twice the unexplained signal on the rows crossing it, each weighted by its share and its samples, reaches $\lambda$. The solution of this problem, a non-negative Lasso \cite{ref6}, is what this paper calls the fit. Every corridor participates. Clean rows hold the elements they cross near zero, and degraded rows pool their unexplained signal on the elements they share. No corridor is labelled degraded or clean, so the fit needs none of the thresholds such labels would take. The penalty is set in the units of the signal, $\lambda$ = 2 $\tau$ W / n, with $\tau$ the reporting threshold of Section~\ref{sec:4.2.4}. For delay, whose threshold is relative, $\tau$ is 7.5\% of the median reference p95 of the interval's rows: 1.4 ms in the 11-13 October window. The bar follows from the threshold and the interval alone, so it is the same in every bootstrap replicate and does not move with the faults of the window. The penalty decides which elements enter. Their values are then re-estimated without it by non-negative least squares, so a reported value carries no shrinkage.

For loss the model holds to first order. A path loses 1 $-$ $\Pi$(1 $-$ $p_e$) over its elements. At the rates reported here this is close to $\Sigma$ $p_e$, and the sum overstates it only where two elements of one path each lose tens of percent. For delay, a constant added on one element moves the p95 excess of every path crossing it by that constant, once the path is above its reference p95, and such excesses add. A delay that varies from packet to packet, such as queueing that comes and goes, does not add this way: the p95 of a path through two such elements is not the sum of the rises each causes alone, and a constant delay on a load-balanced branch does not raise the p95 in proportion to the share of traceroutes that cross it. There the values are an approximation. Throughput is a minimum along the path, and retransmits depend on the sender's TCP stack. Neither is a sum over elements, so neither enters the fit: their degraded tests are counted on the cards (Section~\ref{sec:4.2.4}).

\subsubsection{Identifiable segments and uncertainty}\label{sec:4.2.3}

Two elements crossed by exactly the same rows with the same shares cannot be separated by any method. Their columns are merged before the fit and reported as one segment: in the largest interval of the 11-13 October window, 3,673 elements become 3,205 columns. Columns with a cosine similarity of at least 0.98 trade the attribution from one fit to the next, so they are grouped for reporting, with their sum as the value. Other dependencies remain, such as a shared hop against the parallel links below it, or an end against its last link. There the penalty's preference for fewer elements decides, a modelling choice and not an identification by the measurements. Uncertainty comes from 200 bootstrap replicates of the fit, each on the interval's hours resampled with replacement, each hour with all its rows. The replicates thus vary the hours seen and not the host pairs, which define what can be told apart. A segment's range is the 5th to 95th percentile of its value over the replicates and its stability the share of replicates in which it stays above the reporting threshold. The range is descriptive, not a confidence interval, since an interval's hours are not exchangeable. The reporting rule needs no confidence interval. An element seen in one hour of twelve is absent from 35\% of the replicates, so asking for 90\% asks for evidence in about three hours of an interval.

\subsubsection{Reporting rule}\label{sec:4.2.4}

A segment is reported when its estimate is at least a reporting threshold and stays above it in at least 90\% of the bootstrap replicates. A segment made only of cuts is judged, and its range read, on the replicates that drew its rows, and it needs rows from two host pairs or more. Nearly collinear sets that are not grouped, such as a shared ingress segment and the entry links into it, trade one value between replicates, and neither holds it in 90\% of them. A set that fails alone is therefore joined by the sets whose rows lie mostly inside its own and whose values move against it over the replicates (correlation $-$0.5 or below). The sum is reported when it passes the rule with at most half the variance of the first set alone, and the card names every element of it. The threshold is one number per signal, taken from the triage (Section~\ref{sec:3.1}) so that a segment is reported when it carries, on average over the interval, as much as a corridor whose samples just meet the triage's share rule. It is the per-sample threshold scaled by the share of samples the triage requires, 15\%, compared over each 12-hour interval: 0.5\% $\times$ 0.15 = 0.075\% of packets for loss, and 0.5 $\times$ 0.15 = 7.5\% of the reference p95 for delay. A steady degradation below the per-sample threshold is reported too: a loss of 0.1\% on every sample flags no sample but exceeds 0.075\%, and it still slows a long TCP transfer \cite{ref32}. Delay is judged for the median corridor carrying the segment, so a 2 ms addition counts on a 20 ms corridor and not on a 200 ms one. A card also counts, for its corridors, the window's TCP tests with high retransmits and those below the triage's throughput threshold. The same tests give an end check. A site end is named when at least five of its corridors with three or more tests all have two thirds or more of their tests below the throughput threshold with normal retransmits. That card is shown and not alerted. A delay segment with a hop or link that at most a tenth of its corridors' reference traceroutes crossed is read as a route change's: the longer path's propagation placed on the new elements. The card says so, and the alert tier leaves the delay out. Loss on a new path is a fault regardless. Everything above the threshold is kept for the operator, and what to act on stays their decision.

Reported segments are presented as regions. In order of corridor count, a segment joins the first region whose head's corridors include its own and whose elements it touches on those corridors' traceroutes: the same hop, or the one before or after it. The head is the card, and the other pieces are hops of its figure. On the 11-13 October window this brings the 30 reported segments, 26 of loss and 4 of delay, down to 11 cards. A segment reported in several intervals is one card, with the elements of the interval that resolved it to the fewest, the corridors of all its intervals and its latest value. Figure~\ref{fig:5} shows one of them, the Janet segment into RAL.

The complete constants are listed in Appendix~\ref{app:constants}, Table~\ref{tab:constants}.

\section{Evaluation design}\label{sec:5}

There is no ground truth for the location of a research-network fault, so the evaluation combines four sources of evidence. The first is incidents with an operator record, and the second the operators' ticket feed over the measurement period. The third is the fit's ability to predict measurements it was not shown and to find a fault planted in them. The fourth is two events whose place became known from outside the measurements: a move of one site's traffic off a reported region, and a fault at a site's end. All runs use the snapshots of the operational pipeline \cite{ref1}. The older incident windows were re-collected with the detection and reference windows of the live application (Section~\ref{sec:2}), so an incident is judged there as production would judge it.

\subsection{Known incidents}\label{sec:5.1}

Five windows hold an incident with an operator record (Table~\ref{tab:incidents}). In four the route changed, and the reroute cards show the change the operators' record describes. In the fifth, the RAL loss, the operators saw the loss in their own monitoring and placed it inside the reported region.

\begin{table}[!htbp]
\caption{The five incidents with an operator record: where the operators placed the cause, what the system reported and what confirms it. The Taiwan window holds a second loss whose cause is not confirmed.}\label{tab:incidents}%
\footnotesize\begin{tabular}{@{}>{\raggedright\arraybackslash}p{0.16\textwidth}>{\raggedright\arraybackslash}p{0.06\textwidth}>{\raggedright\arraybackslash}p{0.25\textwidth}>{\raggedright\arraybackslash}p{0.26\textwidth}>{\raggedright\arraybackslash}p{0.14\textwidth}@{}}
\toprule
Incident & Date & Operators' placement & System's report & Confirmed by \\
\midrule
\arrayrulecolor{gray!40}
Taiwan router failure & Mar 2023 & entry AS9505 $\rightarrow$ AS24167 & gained AS9505 $\rightarrow$ AS24167; loss at the Taiwan end, 17 corridors & operators \\
\hline
PIC reroute & Sep 2025 & new path via RedIRIS and GÉANT & gained PIC $\rightarrow$ RedIRIS $\rightarrow$ GÉANT, 3 corridors & reroute notice \\
\hline
GÉANT migration & Jan 2026 & TEIN block into APAN-JP & gained TEIN $\rightarrow$ APAN-JP, 16 of 69 flagged, 0 of 399 unflagged & migration notice \\
\hline
Amsterdam-London cable & May 2026 & UK-NL subsea cable & lost Janet $\rightarrow$ CERN, 8 corridors; ticketed link, 20 of 24 exposed & ticket \\
\hline
RAL loss & Oct 2026 & inside RAL's network & Janet segment into RAL, 0.26-0.57\%, 18 corridors (Figure~\ref{fig:5}) & operators; Glasgow move (Section~\ref{sec:5.4}) \\
\arrayrulecolor{black}
\botrule
\end{tabular}
\end{table}

\subsection{Validation against the operators' tickets}\label{sec:5.2}

The operations feed of the GÉANT backbone is an independent record of the incidents on its circuits, with the circuits affected and the times. Over September and October 2026 it lists 24 incidents, and the operators supplied the record of the Amsterdam-London cable fault of May 2026 (Section~\ref{sec:5.1}). Four of these events moved the traffic of mesh corridors for a day or more. A fifth, the Geneva-Milan cut of 25 October, is visible in the traceroutes but too short for a 48-hour window to report. Each of the five has a 48-hour window built around it (Table~\ref{tab:tickets}). The rest of the feed is a matter of visibility: most of the other incidents lasted under two hours or exposed no corridor, and a Madrid-Marseille outage of 14 hours on 21 September left its five exposed corridors on the element. The exposed corridors of an event are those at least half of whose traceroutes in the 72 hours before it crossed the ticketed element. The element is read as the IP adjacency between the named points of presence or as the AS adjacency of a named LHCOPN wavelength. Corridors already degraded under the same rule in the reference window are excluded, since their degradation predates the event.

\begin{table}[!htbp]
\caption{The five backbone events with an operator record: start, duration, the exposed corridors, how many the shift test flagged (in brackets, how many of them the triage classed as rerouting with low performance), how many the reroute attribution named the ticketed element on, and on how many corridors the fit reported a segment at a ticketed point of presence.}\label{tab:tickets}%
\footnotesize\begin{tabular}{@{}>{\raggedright\arraybackslash}p{0.17\textwidth}>{\raggedright\arraybackslash}p{0.08\textwidth}>{\raggedright\arraybackslash}p{0.07\textwidth}>{\raggedright\arraybackslash}p{0.09\textwidth}>{\raggedright\arraybackslash}p{0.09\textwidth}>{\raggedright\arraybackslash}p{0.10\textwidth}>{\raggedright\arraybackslash}p{0.22\textwidth}@{}}
\toprule
Event & Start (2026) & Duration & Exposed corridors & Rerouted (low performance) & Attribution to element & Fit at a ticketed PoP \\
\midrule
\arrayrulecolor{gray!40}
Amsterdam-London cable & 20 May & 734 h & 24 & 21 (12) & 20 & delay on 15, loss on 1 \\
\hline
Geneva-Marseille fibre & 23 Sep & 25.1 h & 30 & 15 (13) & 10 & delay on 11 to 13 \\
\hline
Amsterdam-Frankfurt & 29 Sep & 76.6 h & 11 & 7 (1) & 7 & none \\
\hline
Madrid-Marseille fibre & 10 Oct & 143 h & 6 & 6 (6) & 6 & delay on 2 \\
\hline
Geneva-Milan fibre & 25 Oct & 16.6 h & 21 & 1 (0) & 0 & none \\
\arrayrulecolor{black}
\botrule
\end{tabular}
\end{table}

The routing side follows each event that moved traffic for a day or more: the shift test flagged half or more of the exposed corridors, and the reroute attribution of Section~\ref{sec:3.3} named the ticketed element on most of those (Table~\ref{tab:tickets}). ES-PIC $\rightarrow$ CH-CERN of Figure~\ref{fig:3} is among them. The naming follows in part from the selection, since an exposed corridor is one that crossed the element before the cut removed it. The shift test's counts are the independent part. The Geneva-Milan cut moved 1 of its 21 exposed corridors by the shift test's reading. The detour of nine corridors of the Italian Tier-1 through GARR lasted 2.3 hours: visible in the traceroutes to the minute, and below what a 48-hour window is designed to report.

The fit reported a segment at a ticketed point of presence, an interface of the backbone router there, in three of the five events: 27 of the 194 loss and delay segments it reported in the events' intervals. The 22 segments of the same windows' intervals outside the events, 1 of them at such a point, are too few to compare. In the Amsterdam-London window, which lies inside the month-long event, 19 of the 62 segments are at the two ticketed points of presence: delay at the gateways of the networks that meet there and on the detour's links into Amsterdam, and loss at one gateway in London. The loss at Milan during the Geneva-Milan cut, 0.23\% on 10 corridors, holds in 80\% of the bootstrap replicates, below the 90\% the stability rule requires, because the detour lasted 2.3 hours of a 12-hour interval (Section~\ref{sec:7}). Shorter intervals do not recover it. With 6-hour intervals the Milan loss stays under the rule, and the fit reports about twice as many loss segments over the window. In the held-out test of two windows, 6-hour intervals raise about twice as many unflagged corridors for as many or slightly more flagged ones. The fit never names the trunk itself, because a cut trunk carries no traceroute to fit. The Amsterdam-Frankfurt event, which moved seven corridors onto other paths, left the fit nothing at either end: the reroute attribution named it, the fit could not.

The Amsterdam-London window also holds a detour that GÉANT's ticket does not describe. The traffic from US-MIT, US-GLOW and US-CIT to NL-SARA had crossed ESnet's London to Amsterdam link. In the window it went from London to Geneva and then over ESnet's CERN to Amsterdam link, and its one-way delay rose by 8 to 10 ms. The fit places the rise on that new stretch, in three of the four intervals, on a card of 19 corridors. The triage classed 4 of the 19 as rerouting and flagged none on delay: the detour stays inside one AS, and 10 ms on a 50 ms path stays under the relative threshold.

The tickets validate the reroute attribution where traffic moved, and the fit adds the delay the corridors gained at the place the ticket names, in three of the four events that moved traffic for a day or more.

\subsection{Held-out prediction and a planted fault}\label{sec:5.3}

\textbf{Held-out prediction.} The check hides corridors and asks of each the question the triage answers: given the paths it takes, is it degraded? It is a ten-fold cross-validation by corridor: the corridors of a window are split into ten folds. Each fold's observations are predicted from the fit on the other nine, per interval as in production, as the sum of the element estimates along the hidden corridor's own path. The corridor's score is its largest predicted value over the window, in multiples of its own reporting threshold. The labels are the triage's, per signal (Section~\ref{sec:3.1}). A corridor is flagged when the triage found a degraded window of that signal, and unflagged when none of its samples is above the per-sample threshold. Corridors in between are scored but belong to neither label. Tests-stopped corridors are left out, and firewall-blocked ones never reach the fit. Table~\ref{tab:heldout} gives the area under the ROC curve (AUC) and the true- and false-positive rates at the reporting threshold. The AUC is the probability that a randomly chosen flagged corridor scores higher than a randomly chosen unflagged one: 0.5 is a ranking by chance, 1 a perfect one. Loss transfers to corridors the fit never saw in every window, with a true-positive rate of 93 to 99\% at a false-positive rate of 10 to 17\%. Delay transfers with 71 to 97\% at 6 to 22\%, least in the PIC window and the 11-13 October window, where most delay rises sit on one corridor's own path.

\begin{table}[!htbp]
\caption{Held-out prediction per window and signal: the AUC, the true-positive rate and the false-positive rate at the reporting threshold, as defined in the text. Loss and delay are judged against the triage's per-signal labels: of the 473 to 1,371 scored corridors per window, 25 to 112 are flagged on the signal and 211 to 849 have no degraded sample of it. Ten folds by corridor, one fit per interval. The AUC's interval comes from 1,000 bootstrap resamples of the labelled corridors, with the fits held fixed and the corridors taken as independent, which those sharing a site are not.}\label{tab:heldout}%
\footnotesize\begin{tabular}{@{}>{\raggedright\arraybackslash}p{0.42\textwidth}>{\raggedright\arraybackslash}p{0.26\textwidth}>{\raggedright\arraybackslash}p{0.26\textwidth}@{}}
\toprule
Window (each cell: AUC [95\% interval] $\cdot$ TPR $\cdot$ FPR at the reporting threshold, in~\%) & Loss & Delay \\
\midrule
\arrayrulecolor{gray!40}
11-13 Oct 2026 & 0.96 [0.93-0.98] $\cdot$ 99\% $\cdot$ 16\% & 0.92 [0.87-0.96] $\cdot$ 80\% $\cdot$ 10\% \\
\hline
PIC reroute, Sep 2025 & 0.94 [0.91-0.96] $\cdot$ 93\% $\cdot$ 15\% & 0.94 [0.91-0.97] $\cdot$ 71\% $\cdot$ 6\% \\
\hline
GÉANT migration, Jan 2026 & 0.91 [0.87-0.95] $\cdot$ 93\% $\cdot$ 17\% & 0.97 [0.95-0.98] $\cdot$ 97\% $\cdot$ 15\% \\
\hline
Amsterdam-London cable, May 2026 & 0.95 [0.92-0.98] $\cdot$ 95\% $\cdot$ 16\% & 0.88 [0.80-0.94] $\cdot$ 87\% $\cdot$ 22\% \\
\hline
Taiwan router failure, Mar 2023 & 0.97 [0.95-0.99] $\cdot$ 98\% $\cdot$ 10\% & 0.89 [0.84-0.93] $\cdot$ 85\% $\cdot$ 21\% \\
\arrayrulecolor{black}
\botrule
\end{tabular}
\end{table}

A site average without paths predicts each hidden corridor from the other corridors that share its source or its destination site, averaged per 12-hour interval as the fit is. Against it at the fit's false-positive rate, the fit catches more flagged corridors in nine of the ten window and signal cases, by 30 points or more in two. The site average catches more only for the PIC loss, where the event sits on one site's corridors. By AUC alone it exceeds the fit in that case and comes within 0.01 of it in two more. That is expected where the degradation sits on elements that only one site's corridors cross, as the Taiwan loss does on the commercial entry into the site. The fit's advantage is at the reporting threshold. Appendix~\ref{app:heldout} shows the curves for three windows (Figure~\ref{fig:S1}) and gives two stricter readings, scoring the interior elements alone and hiding whole sites. They keep the picture for loss and weaken it for delay. The test shows that the estimates carry structure shared across corridors. It checks how the corridors rank, not the size of the estimates, which the planted fault checks under the model. Only an operator's ticket can tell whether it sits on the right element inside a segment of collinear elements (Section~\ref{sec:5.2}).

\textbf{Known-truth test.} A planted fault asks what the held-out test cannot: whether the fit finds a location that is known. The plant is additive and constant over the interval, as the model assumes, so the test measures recovery under the model. One 12-hour interval of the 11-13 October window is taken as measured, 6,210 rows over 3,205 columns. An element the fit had left at zero receives 0.3 or 1.0\% of loss on every row that crosses it, in proportion to the share of the row's traceroutes through the element. The reporting rule is then rerun in full. Of the 240 plants on 120 elements, 130 are reported on the segment that holds the planted element: 55 at 0.3\% and 75 at 1.0\%. This depends on how many corridors cross the element and how often. Of the 60 plants on elements crossed by ten or more corridors, 57 are found. Of the 60 on elements crossed by one to nine corridors in at least half of their traceroutes, 53 are found. Of the 120 on elements that one to nine corridors cross in fewer than half, such as a branch of a load-balanced pair or a route taken for a few hours, 20 are found. Where the plant is reported, the segment is the planted element alone in two cases of three, and it carries a median of 99\% of the planted value. No segment that shares no row with a plant is newly reported in any of the 240 plants, since the bar is fixed in the units of the signal. A Boolean localizer on the same plants, a greedy cover of the corridors labelled bad by their mean loss, finds 62 of the 240.

\subsection{A change in the network as a test of the localization}\label{sec:5.4}

\begin{figure}[!htb]
\centering
\includegraphics[width=1.00\textwidth]{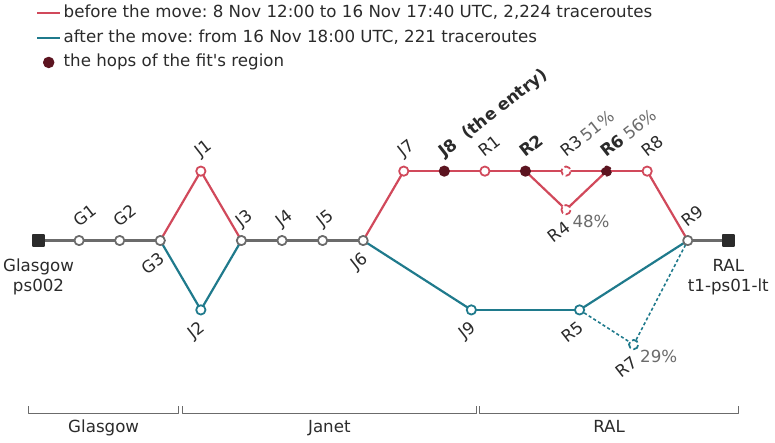}
\caption{The path of UK-GLASGOW $\rightarrow$ UK-RAL to RAL's latency host before and after the move, from the window of 15 to 17 November 2026 and its reference window. Hops are named by network, G for Glasgow, J for Janet and R for RAL, and numbered from the left. Hops crossed in both periods lie on the middle line. The move changed the path at Glasgow's Janet access router and at the entry into RAL, where seven hops gave way to two. The filled hops are the fit's region, the hops J6, S1 and S4 of Figure~\ref{fig:5}, and J8 is the entry. A dashed hop appears in part of its period's traceroutes, with the share beside it. R3 and R4 are equal-cost alternatives. The networks below follow the address ranges. Every hop carries Janet's AS number in the traceroute annotations, RAL's included. The new path is five hops shorter, with a median one-way delay of 6.2 ms against 7.4.}\label{fig:7}
\end{figure}

In the 11-13 October window the nine lossy corridors into RAL, at 0.45 to 1.01\% mean loss, all came from UK Tier-2s, eight of them with perfSONAR hosts outside any overlay prefix in the registry of Section~\ref{sec:2}. Of their probes, 76 to 100\% entered RAL through the entry of Figure~\ref{fig:5}. The other 13 corridors into RAL, 12 of them from overlay prefixes, did not take that entry. Their loss was at or near zero, except on PIC's corridors and one from another Tier-1, which the fit leaves under the reporting rule.

On 16 November 2026 Glasgow's paths to RAL left that entry for RAL's LHCONE entry. Janet's operators report that Glasgow joined LHCONE that afternoon. No other change at the two sites is known to us. The shift test flags both of Glasgow's corridors to RAL, although the AS path did not change (Figure~\ref{fig:7}). The region had been reported in every build since October, so the move tests the localization on the network itself: 2 of its 16 corridors left the region and 14 stayed.

\begin{figure}[!htb]
\centering
\includegraphics[width=1.00\textwidth]{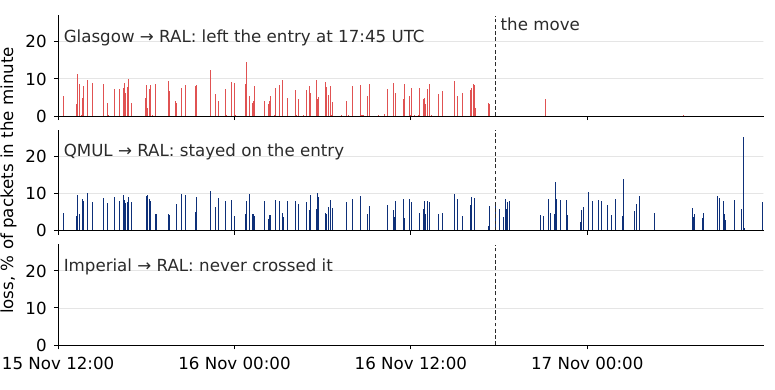}
\caption{Loss per minute into RAL's latency host from Glasgow, QMUL and Imperial, 15 to 17 November 2026 (UTC), one OWAMP stream of 600 packets a minute each. The dashed line is Glasgow's move at 17:\allowbreak{}45 UTC on 16 November. QMUL stays on the old entry throughout, and Imperial on the LHCONE entry, without loss.}\label{fig:8}
\end{figure}

In the window of 15 to 17 November the fit reports the same three hops at 0.23\% of packets [0.13 to 0.31] on the 16 corridors, in all four intervals. The loss went with the entry (Figure~\ref{fig:8}). Glasgow's lossy minutes fell from 161 in the 30 hours before the move to three in the 18 hours after, while the corridors still on the entry kept losing packets. The loss comes in bursts of one or two minutes that the sources on the entry share: 189 of QMUL's 191 lossy minutes fall within a minute of a burst seen by three or more of the seven sources, on both RAL hosts. Delay does not move in the bursts, nothing shows in the reverse direction, and traceroute probes sent in them answer at every hop. The drop touches the test streams and not the probes.

The test confirms the region at the resolution the fit stated. The move replaced the whole stretch between the last shared Janet hop and RAL's last router (Figure~\ref{fig:7}), so it cannot split the three hops the fit merged. For a fault that affects all traffic through an element, it does exclude what the new path shares with the old one or with other sites: Glasgow's routers and its new Janet access router, the Janet hops before the paths part, RAL's LHCONE entry and RAL's last router, each crossed by 8 to 54 other corridors, most of them clean. A device on a shared hop that treats the two kinds of traffic differently would escape it. The test names neither the device nor the cause. Janet's operators place the loss inside RAL's network and attribute it to RAL's firewall, which handles LHCONE and general R\&E traffic differently. The measurements agree without singling out the device: two of the region's three hops are in an address block registered to RAL, and the loss followed the general R\&E entry.

\subsection{A fault at a site's end}\label{sec:5.5}

On 17 November 2026 the throughput into and out of QMUL fell to 1 Gb/s. The site's administrators traced it to a network card that had fallen back from 25 to 1 Gb/s after a firmware upgrade. The fault lies at one end of the paths, outside every network they share, and its place is known, so it tests whether the reports point to a site when the problem is the site's own. The window of 17 to 19 November, 12:\allowbreak{}00 UTC, lies inside the fault, with its reference window before it.

\begin{figure}[!htb]
\centering
\includegraphics[width=1.00\textwidth]{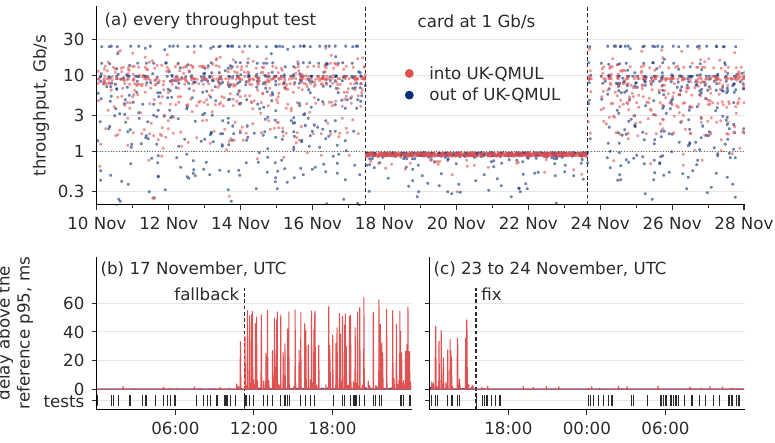}
\caption{UK-QMUL's network card at 1 Gb/s, 17 to 23 November 2026. (a) Every throughput test into and out of QMUL's bandwidth host, the card's fallback and fix dashed. (b, c) One-way delay into and out of QMUL's latency host above each corridor's reference p95, per minute and the median over corridors: (b) on the day the card fell back, (c) in the 24 hours around its fix. Ticks mark the start of each throughput test into QMUL, and the dashed line the change. No test ran into QMUL from 18:\allowbreak{}00 to midnight on 23 November.}\label{fig:9}
\end{figure}

The throughput tests show the fault directly (Figure~\ref{fig:9}). From 17 to 23 November all 868 tests into and out of QMUL's bandwidth host ran at 1.05 Gb/s or less, 0.93 Gb/s at the median in both directions, which is what TCP carries over a 1 Gb/s link. The tests before and after ran up to 22 and 24 Gb/s. Loss barely moved. The delay rose into QMUL only, and mostly in the minutes of the throughput tests: 62\% of those minutes were more than 2 ms above each corridor's own p95 of the days before, 3.3 ms at the median, against 15\% of the other minutes. Packets wait in a queue while a throughput test fills the slow link, and the timing suggests that the latency tests pass the same point. The rise began with the fallback and ended with the fix.

The triage flagged 13 of the 15 corridors into QMUL on delay and, on throughput, all 10 that had the four tests the rule needs. The delay fit reports a segment at QMUL's end in all four 12-hour intervals, 2.3 to 3.3 ms above the reference p95 on the 15 corridors into QMUL, and it explains all of their delay at the median corridor. In the interval that resolves it best, the segment is the last link into the latency host and the host itself. In the other three it is their sum with QMUL's routers and Janet's last router before QMUL, which every corridor crosses. The loss fit reports nothing at QMUL, and out of QMUL neither fit reports a segment. The end check of Section~\ref{sec:4.2.4} names QMUL as the receiving end: the 15 corridors into QMUL with three or more tests, 10 of them among the 15 the triage judged, have all 113 of their tests below the threshold. It does not name QMUL as the sending end, because four of the 14 such corridors out of QMUL had a reference median of 0.5 to 1.1 Gb/s, which a 1 Gb/s cap barely lowers.

The reports point to QMUL's end, where the operators found the fault, and to nothing the paths share, each on the signal that carries it. With every corridor into the site affected, a site average would name QMUL too. What the fit adds is that the networks the paths share stay clear up to Janet's last router before QMUL. They do not give the device, and the cause came from the operators. The sending end shows the limit of a check that needs every corridor at an end. Section~\ref{sec:7} returns to telling such a local problem from one in the shared networks.

\section{Operations}\label{sec:6}

The system runs as a scheduled build that writes a snapshot (the triage tables, both attributions, the cards) and a dashboard that reads the latest one.

\textbf{Dashboard.} It is public \cite{ref52} and has three views. A heatmap shows the outcomes per corridor (Figure~\ref{fig:2}). A page per corridor shows its score, delay, loss, throughput and retransmit history, and its reference and window paths side by side (Figures~\ref{fig:3} and \ref{fig:4}). A localization page shows one card per reported finding or region, with the attributed values, their ranges and timeline, and the carrying corridors with their triage classes.

\textbf{Alerts.} Every build turns its findings into network events, ranked by severity and then by the number of sites reached. An event is posted to the operations channel, with its card attached, when it enters the alert tier (Table~\ref{tab:constants}), and is followed there as ongoing and as resolved. The channel gets at most one post in twelve hours and never a repeat of an unchanged event. A card names only the networks whose hop carries a substantial share of its corridors' traceroutes. Per-site alarms on the same events, tagged by site and network AS number, are designed for the collaboration's Alarms \& Alerts service. Over four builds between 4 and 17 November 2026 a build held 10 to 19 events, 2 to 5 of them in the alert tier.

\textbf{Hand-off, archive and feedback.} The system reports that packets are lost between two sites and names the segment, not whether any transfer suffered. That question is answered in the channel from the logs of the File Transfer Service (FTS), the sites' traffic rates, the site registry and the support tickets. Every reported finding keeps a page for 90 days after it was last seen, with the data it was derived from. The pages are the unit of discussion with the network operators: the RAL finding of Sections~\ref{sec:5.1} and \ref{sec:5.4} was taken to the operators of both networks as a link to its page. Verified findings and the research networks' trouble tickets, matched to findings by time and by the networks and sites they name, are the labels the evaluation of Section~\ref{sec:5} lacks.

\section{Discussion and limitations}\label{sec:7}

\textbf{Additivity.} For loss and delay the model is a first-order description (Section~\ref{sec:4.2.2}), exact for neither: a path through two heavy-loss elements is over-predicted, and for a delay that varies from packet to packet the sum is only an approximation.

\textbf{Interconnects between networks.} Many findings of Section~\ref{sec:5} lie at an interconnect between two networks. These are the hardest places to localize. When all traffic between two networks crosses one interconnect, the routers on both sides and the link between them are crossed by the same corridors and stay one segment. The interconnect is also where each operator's view ends, so a segment that spans it, with both networks named, is the evidence both need.

\textbf{Event duration.} The localization reports degradations that last a few hours of a 12-hour interval. A segment must hold in 90\% of the bootstrap replicates, each resampling the interval's hours, and evidence confined to one hour is missing from 35\% of them. Briefer events are still seen by the triage, whose windows slide by the hour, and on the corridor pages, but they rarely reach a card.



\textbf{Beyond the LHC.} Nothing in the method is specific to the LHC: it needs end-to-end delay, loss and throughput tests between sites, traceroutes of the same paths, and no access to the networks in between. 

\textbf{Future directions.} Three remain open. A known-good routing state per pair, fed by the ticket feedback of Section~\ref{sec:6}, would keep a reference window that already holds a change from blunting the shift test. Whether all of a site's corridors changed at once, in both directions and on unchanged paths, would tell a local finding from a shared one. A routing matrix without the links across non-responsive hops would stop charging a non-responsive hop to its neighbours (Section~\ref{sec:4.2.1}).

\section{Conclusions}\label{sec:8}

This paper shows that a fault in a multi-domain research network can be narrowed to a region by the people who do not own it, from the measurements between its sites. An operator of the WLCG with a slow transfer sees which corridors are affected, whether the route moved and which segment of the path to point at, with evidence that can be forwarded. \textbf{The answer needs no router access, SNMP or cooperation of the networks in between, which enter only to confirm it.}

Two ideas carry the result, and neither is specific to this mesh. Healthy corridors are evidence: the localization fits every corridor at once and never labels one degraded first. And resolution is reported as the data allows: what the measurements cannot separate is one segment with a range. The limits come from the data. Collinear elements stay one segment, an element that few corridors cross in part of their traceroutes is mostly missed (20 of 120 planted faults were found), and throughput and retransmits are counted beside the segments, since they do not add. The first two narrow with coverage: an element is found when ten or more corridors cross it (57 of 60 planted faults), and neighbouring elements separate when some corridor crosses one without the other. More sites, and hosts that keep all their tests running, add such corridors. What remains is a test on a multi-year operator ticket log, which would measure the system against every incident the operators recorded, and the deployment of the per-site alarms designed for the collaboration's alerting service.
\backmatter


\section{Acknowledgements}

We acknowledge the support of the National Science Foundation, which provided long-term support for this work via IRIS-HEP (NSF OAC-1836650).

We thank GÉANT for the operations feed and the incident notices of its backbone, the external record against which Sections~\ref{sec:5.1} and \ref{sec:5.2} evaluate the system, and Jisc for investigating the loss into RAL with us and for confirming the interfaces and the location of the loss described in Section~\ref{sec:5.4}.

\bmhead{Data Availability Statement}

This manuscript has associated data in a data repository. [Authors' comment: The measurements are public in the OSG/WLCG perfSONAR Elasticsearch. The operators' tickets of Section~\ref{sec:5.2} are not public.]

\bmhead{Code Availability Statement}

The code is not publicly available.

\bmhead{Author contributions}

P. Vasileva designed the work and its methods, wrote the software, performed the analysis and the evaluation, and drafted the manuscript. I. Vukotic contributed to the deployment of the system in production. M. Babik, A. Penev, Y. Shavitt and S. McKee contributed to the interpretation of the results and to the direction of the work. All authors revised the manuscript critically for important intellectual content, approved the version to be published, and agree to be accountable for all aspects of the work.

\bmhead{Competing interests}

The authors declare no competing interests.

\clearpage
\bibliography{refs}
\clearpage

\begin{appendices}
\renewcommand{\theHtable}{appendix.\thesection.\arabic{table}}
\renewcommand{\theHfigure}{appendix.\thesection.\arabic{figure}}

\section{Held-out prediction}\label{app:heldout}
\begin{figure}[!htb]
\centering
\includegraphics[width=0.9\textwidth]{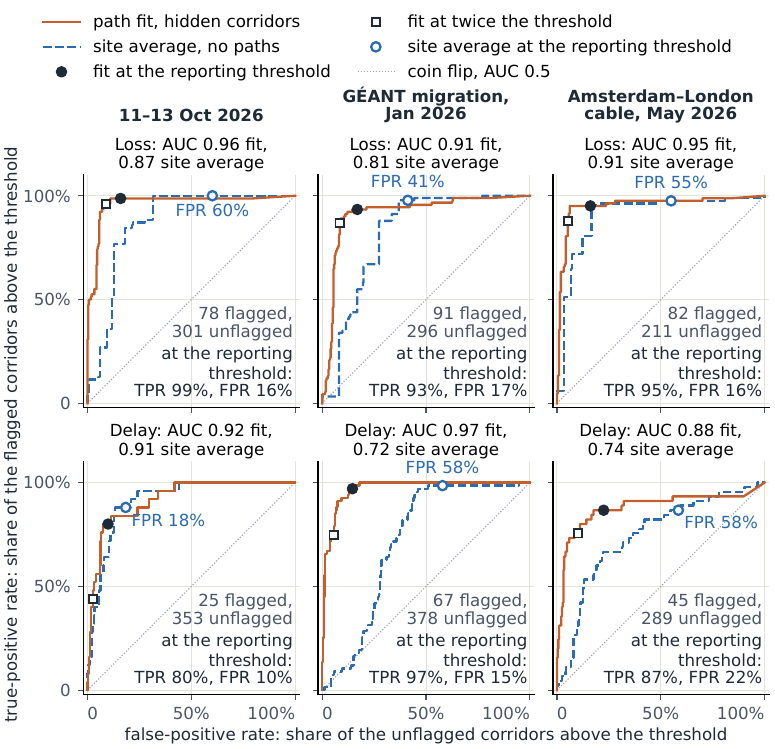}
\caption{Held-out prediction for loss (top row) and delay (bottom row) in the 11-13 October window, the GÉANT migration and the Amsterdam-London cable window. Each curve is the true-positive rate, the share of the flagged corridors above the threshold, against the false-positive rate, the share of the unflagged corridors above it. The threshold slides over the corridors' scores in multiples of their own reporting threshold. The solid curve is the path fit on the hidden corridors, the filled dot the reporting threshold and the square twice it. The dashed curve is the site average without paths, averaged per 12-hour interval as the fit is. At its own point, the open circle, it catches about as many flagged corridors, but at a false-positive rate of 10 to 60\% for loss and 18 to 58\% for delay over the five windows, against the fit's 10 to 17\% and 6 to 22\%. The counts in each panel are the labelled corridors.}\label{fig:S1}
\end{figure}


\clearpage
\section{The method's constants}\label{app:constants}

\begingroup
\setlength{\intextsep}{4pt plus 2pt minus 2pt}%
\begin{table}[!htbp]
\caption{The method's constants, by stage.}\label{tab:constants}%
\footnotesize\begin{tabular}{@{}>{\raggedright\arraybackslash}p{0.16\textwidth}>{\raggedright\arraybackslash}p{0.17\textwidth}>{\raggedright\arraybackslash}p{0.60\textwidth}@{}}
\toprule
Stage & Constant & Value \\
\midrule
\arrayrulecolor{gray!40}
Per-sample flags & retransmit level & the pair's usual level $\geq$ 0.46\% of segments: marked as chronically high, not a flag \\
\hline
Sliding windows & recent & a degraded window ending within 24 h \\
\hline
 & tested before & $\geq$ 200 loss or delay samples, $\geq$ 8 TCP tests in the reference window \\
\hline
 & delay and loss windows & 6 h, sliding by 1 h; judged on $\geq$ 18 samples; degraded at $\geq$ 15\% of them \\
\hline
 & throughput window & the 48 h of the detection window; judged on $\geq$ 4 tests; degraded at $\geq$ 3 low tests, two thirds or more of them, and more than the pair's reference share gives under a one-sided binomial test at 5\% \\
\hline
Routing-change detector & graph & ASN and IP nodes; public IPv6 hops coarsened to /64; IPv6 tests only \\
\hline
 & embeddings & dimension 32, skip-gram window 5, 300 walks per source network of length max(10, the 90th percentile of path lengths) \\
\hline
 & score & 0.6 $\times$ embedding distance (to the pair's reference centroid, over its 95th-percentile spread) + 0.4 $\times$ structural deviation (over the reference interquartile range); the usual path length and TTL-gap count are the pair's reference medians \\
\hline
 & per-pair threshold & 80th percentile of the reference composite, floored at 0.3; per host pair with $\geq$ 200 traceroutes \\
\hline
Shift test & stability & RSI = clip(1 $-$ 2 $\sigma$, 0, 1) over $\geq$ 20 scores; stable at $\geq$ 0.8 \\
\hline
 & shift & stable corridors: $\Delta$p95 $\geq$ 0.05, or the Wasserstein distance above the shared cutoff; noisy corridors: the Wasserstein distance and the KS statistic above their shared cutoffs, and KS p $<$ 0.05; a shared cutoff is the 95th percentile of the corridors' reference-internal half-against-half distances ($\geq$ 5 corridors) \\
\hline
 & uplift & $\Delta$ anomaly rate $\geq$ 0.05 or $\Delta$ median $\geq$ 0.01 \\
\hline
 & data & $\geq$ 20 traceroutes in each window \\
\hline
Reroute attribution (Section~\ref{sec:3.3}) & lost / gained element & lost: $\geq$ 30\% of the corridor's reference traceroutes carried it and $\leq$ 5\% of the window's, or its share fell by 50 points; gained is the mirror \\
\hline
 & control and reporting & one-sided Fisher exact test, flagged corridors against the unflagged (uncategorized and healthy); reported at p $\leq$ $10^{-4}$, or without a test when no unflagged corridor used the element; $\geq$ 3 flagged corridors for a card and an alert; a flagged corridor on no such card keeps a card of its own when its AS path changed or its traceroutes fork around the change \\
\hline
Triage & firewall-blocked & $\geq$ 10 reference loss tests with $\geq$ 80\% at total loss and $\geq$ 10 window tests with more than half at total loss, unless throughput shows $\geq$ 3 aligned events or a rate $\geq$ 0.30 \\
\hline
 & rerouting with low performance & $\geq$ 5 degraded samples and, on average over them, $\geq$ half of the traceroutes within $\pm$15 min of a sample anomalous; or $\geq$ 3 low throughput tests, two thirds or more of them aligned with anomalous traceroutes \\
\hline
Localization fit & exclusions & host pairs with a mean loss $\geq$ 90\% (blocked, not degraded) \\
\hline
Alert tier & segment & current in the last interval, above the reporting threshold in $\geq$ 97\% of the bootstrap replicates, low end $\geq$ threshold, value $\geq$ 2 $\times$ threshold, $\geq$ 3 corridors, $\geq$ half of them flagged by the triage; a delay segment with a hop or link that at most a tenth of its corridors' reference traceroutes crossed is not alerted \\
\hline
 & networks named & a hop carrying $\geq$ 25\% of the corridors' traceroutes \\
\hline
 & severity & critical at loss $\geq$ 2\% or added delay $\geq$ 50 ms; major for loss or delay; minor otherwise \\
\arrayrulecolor{black}
\botrule
\end{tabular}
\end{table}
\endgroup

\clearpage
\end{appendices}

\end{document}